\documentclass[referee]{raa}            

\usepackage{graphicx,times}             
\usepackage{amssymb,amsmath}
\usepackage{CJK}
\usepackage[pagebackref=true]{hyperref}
\graphicspath{{./}{figures/}}
\usepackage{subcaption}
\usepackage[sort]{natbib}
\usepackage{booktabs}
\begin{document}
\begin{CJK*}{UTF8}{gbsn}

  \title{ Photometric Throughput Curve Inversion via Bayesian Inference: A New Approach to CSST-MCI Flux Calibration }

   \volnopage{Vol.0 (20xx) No.0, 000--000}      
   \setcounter{page}{1}          

\author{Jing Zhong (钟靖) \inst{1}
\and Zhenya Zheng (郑振亚)\inst{1}
\and Zhaojun Yan (颜召军)\inst{1}
\and Wei Chen (陈维)\inst{1}
\and Fang-Ting Yuan (袁方婷) \inst{1}
\and Chunyan Jiang(姜春艳)\inst{1}
\and Xiyan Peng(彭喜衍)\inst{1}
\and Lu Li(李璐)\inst{1}
\and Chun Xu (许春)\inst{1}
\and Huanyuan Shan (陕欢源)\inst{1}
\and Yang Yang (杨炀)\inst{1}
\and Zhenlei Chen (陈震雷)\inst{1}
   }

   \institute{Shanghai Astronomical Observatory, Chinese Academy of Sciences, 80 Nandan Road, Shanghai 200030, China\\
          {\it e-mail: jzhong@shao.ac.cn }
}

\abstract{ A high-precision photometric flux calibration method based on Bayesian inference is proposed for the Multi-Channel Imager (MCI) of the China Space-station Survey Telescope (CSST). The MCI is equipped with 30 broad-, medium- and narrow-band filters. The traditional calibration method using a standard photometric system and color term correction introduces obvious chromatic errors for filters with large passband differences, and cannot satisfy the high-precision photometric requirement. Taking Gaia XP low-resolution spectra as prior information and combining MCI simulated data, we directly invert the system throughput curve and flux conversion coefficients via the MCMC algorithm within the Bayesian framework. Comprehensive simulations incorporating PSF, instrumental effects and celestial background noise are carried out on the dense star cluster NGC 2477. The results show that the inverted throughput agree well with the true values, and the zero-point calibration error is kept within 0.005 mag. Statistics of the calibrated magnitude residuals show that the median residual is 0.001 mag, with a median absolute deviation as low as 0.004 mag. This method achieves excellent calibration accuracy and can provide solid technical support for high-precision photometric observations of CSST-MCI.
}

   \authorrunning{Zhong et al.}            
   \titlerunning{CSST-MCI Flux Calibration}  

   \maketitle

%
%
\section{Introduction}
The China Space-station Survey Telescope (CSST) is China's first large-aperture space-based optical astronomical telescope\citep{2026SCPMA..6939501C}. Equipped with five instruments, it integrates multiple functions, including multi-band imaging, large-field surveys with slitless spectroscopy, and various types of precise astronomical observations. Planned to operate in orbit for ten years, it is expected to achieve major breakthroughs in numerous research fields such as cosmology, galaxies and active galactic nuclei, the Milky Way and nearby galaxies, stellar science, exoplanets and solar system objects, astrometry, and variable/transient sources.

As the core instrument aboard the CSST, the Multi-Channel Imager (MCI) \citep{2026RAA....26e5020Z} is dedicated to several core scientific objectives: unveiling the mysteries of the early universe through ultraviolet ultra-deep field observations, supporting the main survey in achieving high-precision flux calibration, and conducting independent observations to explore diverse astronomical phenomena. To fulfill these goals, the MCI must meticulously design and implement an optimized on-orbit flux calibration scheme to enable precise measurement of the radiation flux from target celestial objects.

High-precision flux calibration serves as the cornerstone for accurately studying the properties of celestial objects, and its quality directly dictates the scientific output of astronomical observation programs. For space-based optical facilities, establishing reliable flux calibration solutions has long been a core focus—two prominent examples being the Hubble Space Telescope (HST) and Gaia, each with its own mature framework.

HST developed the CALSPEC calibration star spectral library using its onboard spectrophotometric instruments (FOS, STIS, NICMOS), conducting absolute flux calibration of these stars through spectral energy distribution (SED) fitting. The absolute flux scale of CALSPEC is anchored by three primary DA white-dwarf standards (G191B2B, GD153, GD71), identified via long-term monitoring; these three primary standards have V-band magnitudes ranging from 11 to 13 mag, while the full CALSPEC library contains many additional secondary spectrophotometric standards ~\citep{2007ASPC..364..315B}.

Gaia, by contrast, constructed a catalog of 200$–$300 spectrophotometric standard stars (SPSS) using ground-based 2- to 4-meter telescopes across Earth’s Northern and Southern Hemispheres. Most of these stars are white dwarfs, though they also include various other stellar types. Distributed as uniformly as possible across the sky, the stars have magnitudes ranging from 8 to 15 mag. This SPSS network, with the above size, stellar composition and magnitude coverage, defines the external absolute flux scale for Gaia, which is distinct from Gaia’s internal photometric and spectrophotometric calibration scheme that homogenizes instrumental responses across the focal plane and observing epochs ~\citep{2012MNRAS.426.1767P,2021MNRAS.503.3660P}. These celestial objects serve as key benchmarks for flux calibration in Gaia’s survey, providing a "reference scale" for on-orbit calibration ~\citep{2016A&A...595A...7C}.

At its core, flux calibration involves converting the photoelectric data recorded by a detector into the magnitude values of a specific photometric system.  This process can be described by the following equations:
\begin{equation}	
\label{eq:1}
\begin{aligned}
    MAG_{phot} &=-2.5~\log~(total~ counts ~[e^- s^{-1}]) + Zpt \\ 
    &= MAG_{inst}+Zpt
\end{aligned}
\end{equation}
where MAG$_{phot}$ is the magnitude value of the photometric system, the total counts are the photoelectric count of the detector, Zpt is the magnitude zero-point corresponding to this photometric system, and MAG$_{inst}$ is the instrumental magnitude.

In practical observations, to determine the calibration zero-point (Zpt) of the photometric system, standard stars with known brightness are typically utilized for flux calibration. For instance, the Landolt standard stars in the UBVRI photometric system are observed for calibration\citep{1983AJ.....88..439L}. The magnitude values of these standard stars in the UBVRI photometric system are well-known and exhibit excellent internal consistency. The instrumental Zpt of the photometric system can be determined by comparing the measured photometric results of the standard stars (MAG$_{inst}$ ) with their known magnitude values (MAG$_{std}$) in the photometric system. 

However, due to the inherent differences in detectors, filters, and optical path systems between different photometric systems, it is essential to perform color term corrections\citep{2015ApJ...799..133Y}. This correction transforms the known magnitude values of a standard photometric system (MAG$_{std}$) into those of the observed system (MAG$_{phot}$), as expressed by
\begin{equation}	
\label{eq:2}
\begin{aligned}
     MAG_{std}=MAG_{phot}+f_c \\
\end{aligned}
\end{equation}
where $f_c$ is the color term corrections. Substituting equation~\ref{eq:1} into the above formula, we obtain:
\begin{equation}
\label{eq:3}
\begin{aligned}
    MAG_{std} &= MAG_{inst} + Zpt + f_c
\end{aligned}
\end{equation}

It can be seen that when performing flux calibration using a standard photometric system with known magnitude values, one must not only determine the zero point but also measure the color term $f_c$.

The CSST-MCI terminal is equipped with 30 filters covering broad, mid, and narrow band types, while common standard photometric systems (e.g., the ugriz mid band photometric system of the Sloan Digital Sky Survey \citep{1996AJ....111.1748F}) usually adopt only a single bandwidth. If the traditional method of ‘standard photometric system + color term correction’ is adopted, filters with bandwidths similar to that of the standard photometric system will achieve good consistency in color term correction and high photometric accuracy. The magnitude of color errors, however, is not simply determined by whether a filter is broad- or narrow-band; instead, the performance of color transformation depends on the mismatch between the full system response functions. Narrow-band filters are more likely to introduce large color errors because of their sensitivity to local spectral features, whereas broad-band filters can still yield accurate color transformations when their passbands are sufficiently similar to those of the standard system. This is extremely detrimental to the MCI’s subsequent scientific research and severely undermines its scientific potential. Thus, developing an optimized on-orbit flux calibration scheme tailored to the MCI is essential to fulfilling its scientific goals.

\section{Algorithm Description}
For a real photometric system with a certain bandwidth, the goal of flux calibration is to establish the mapping relationship between the detector's recorded values and the true physical flux density. Excluding the influence of the Earth's atmosphere and other environmental factors, this flux conversion coefficient depends entirely on the overall throughput curve of the photometric system. This can be written as :
\begin{equation}	
\label{eq:4}
f_{\lambda}(P)=T(P) \times C(P) 
\end{equation}
where $f_{\lambda}(P)$  is the average flux density per unit wavelength of a celestial object through the photometric system with the observation passband (P), $T(P)$ denotes the flux conversion coefficient of the photometric system, and $C(P)$ refers to the detector's recorded values, expressed in units of $e^{-1}s^{-1}$. 

By adopting the Space Telescope (ST) magnitude system\citep{1986HiA.....7..833K}, the STMAG is expressed as:
\begin{equation}	
\label{eq:5}
\begin{aligned}
    \rm STMAG(P) & = -2.5~\log[f_{\lambda}(P)]-21.10 
\end{aligned}
\end{equation}
Substituting equation~\ref{eq:4} into the above formula, equation~\ref{eq:5} can be written as:
\begin{equation}	
\label{eq:6}
\begin{aligned}
    \rm STMAG(P) & = -2.5~\log[T(P) \times C(P)]- 21.10 \\
             & = -2.5~\log[T(P)]-2.5~\log[C(P)]- 21.10\\
             & = -2.5~\log[C(P)]+ \rm STMAGZpt(P)
\end{aligned}
\end{equation}
Therefore, the zero point of STMAG(P) is defined as:
\begin{equation}	
\label{eq:7}
\begin{aligned}
    \rm STMAGZpt(P) & = -2.5~\log[T(P)]- 21.10 
\end{aligned}
\end{equation}    
This enables converting the photometry system's zero-point calculation into that of its mapping relationship.

Similarly, as the magnitude system analogous to the ST magnitude system, the AB magnitude system \citep{1964ApJ...140..689O}  is defined for a constant flux density per unit frequency and can be expressed as:
\begin{equation}
\label{eq:8}
\begin{aligned}
   \rm ABMAG(P) & = -2.5~\log[f_{\nu}(P)]- 48.60
\end{aligned}
\end{equation}
where $f_{\nu}(P)$ is the average flux density per unit frequency, with units of erg s$^{-1}$ cm$^{-2}$ Hz$^{-1}$. 

Using the conversion relation $f_{\nu}$(P)=$f_{\lambda}(P)\lambda^2/c$, and the alternative definition of $f_{\lambda}(P)$ ~\citep{2005PASP..117.1049S}:
\begin{equation}	
\label{eq:9}
    f_{\lambda}(P) \equiv  \frac{\int{}{} \lambda f_{\lambda} P_{\lambda} ~{\rm d}\lambda }{\int{}{} \lambda P_{\lambda} ~{\rm d}\lambda}
\end{equation}
where $f_{\lambda}$ represents the spectral flux of a celestial object, $P_{\lambda}$ is the throughput curve of the observational passband (P), and the zero point of ABMAG(P) is derived as:
\begin{equation}
\label{eq:10}
\begin{aligned}
   \rm ABMAGZpt(P) & = -2.5~\log[T(P)]- 21.10 \\
   & - 5~\log \sqrt{\frac{\int{}{}P_{\lambda} \lambda ~{\rm d}\lambda }{\int{}{}P_{\lambda}/\lambda ~{\rm d}\lambda}} + 18.6921
\end{aligned}
\end{equation}

For a celestial object with a known spectral flux $f_{\lambda}$, as long as the throughput curve $P_{\lambda}$ of the photometric system is accurately determined, the average flux density per unit wavelength  $f_{\lambda}(P)$  after passing through the photometric system can be derived via Equation~\ref{eq:9}. Furthermore, by combining it with Equation~\ref{eq:4}, the flux conversion coefficient of the photometric system can be established, and thus its calibration zero-point can be obtained (Equation~\ref{eq:7} or ~\ref{eq:10} ).

\section{Algorithm Implementation}

In the Gaia era, large surveys provide extensive low-resolution spectra, including Gaia XP spectra, whose spectral fluxes are calibrated to better than 1\% accuracy \citep{2023A&A...674A...3M}. By observing dense stellar fields with CSST--MCI, we can combine the MCI count rates of calibration stars with their Gaia XP spectra to constrain the wavelength-dependent throughput of the MCI photometric system. Laboratory measurements of the instrumental response provide informative but uncertain prior constraints on the throughput, which are updated using the on-sky observations. Assuming that the filter throughput is spatially uniform across the field of view, this calibration enables us to determine the photometric zero point and establish the flux scale of the MCI photometric system.

We formulate the flux calibration as a Bayesian inference problem. For each calibration star $i$, the observational data consist of its MCI count rate $C_i$, the corresponding count-rate uncertainty $\sigma_{C,i}$, and its Gaia XP spectral-flux measurements $x_{ik}$ with associated per-wavelength uncertainties $\sigma_{ik}$, sampled at wavelengths $\lambda_k$. We denote the observational data by $\mathcal{D}_{\rm obs}=\{C_i,\sigma_{C,i},x_{ik},\sigma_{ik}\}$, where $i=1,\ldots,N$ and $k=1,\ldots,K$.

The throughput at the sampled wavelengths is represented by $\boldsymbol{P}=(P_1,\ldots,P_K)$, where $P_k=P_{\lambda_k}$. The flux-conversion coefficient, denoted by ($T$), is determined by the throughput rather than sampled as an independent parameter:~\citep{2005PASP..117.1049S}:
\begin{equation}
T
=
\frac{hc/A}
{\displaystyle\int \lambda P_\lambda\,{\rm d}\lambda}
\approx
\frac{hc/A}
{\displaystyle\sum_{k=1}^{K}w_kP_k\lambda_k}
\end{equation}
where $h$ is Planck's constant, $c$ is the speed of light, $A$ is the telescope collecting area, and $w_k$ denote the trapezoidal-integration weights for the wavelength grid. The wavelength units adopted for the integral and for $hc$ must be consistent.  Thus, $T$ is a derived quantity rather than an independent model parameter, and the parameter vector sampled during inference is $\boldsymbol{\theta}=\boldsymbol{P}$.

For star $i$, the model-predicted MCI count rate is the throughput-weighted mean Gaia XP spectral flux divided by $T$: 
\begin{equation}
\begin{aligned}
\mu_i(\boldsymbol{\theta})
&= \frac{1}{T}
\frac{
\displaystyle\int \lambda P_\lambda x_i(\lambda)\,{\rm d}\lambda
}{
\displaystyle 
\int \lambda P_\lambda\,{\rm d}\lambda
}
&\approx
\frac{1}{T}
\frac{
\displaystyle\sum_{k=1}^{K}w_k\lambda_kP_kx_{ik}
}{
\displaystyle \sum_{k=1}^{K}w_k\lambda_kP_k
}
\end{aligned}
\end{equation}
Thus the XP spectrum is weighted by $\lambda P_\lambda$ and normalized by the integrated throughput $\int \lambda P_\lambda\,{\rm d}\lambda$. The wavelength-bin widths are included through the trapezoidal weights; no additional bin-width factor is applied. With the adopted definition of $T$, this expression can
equivalently be written as:
\begin{equation}
\begin{aligned}
\mu_i(\boldsymbol{\theta})
=
\frac{A}{hc}
\int \lambda P_\lambda x_i(\lambda)\,{\rm d}\lambda
\approx
\frac{A}{hc}
\sum_{k=1}^{K}w_k\lambda_kP_kx_{ik}
\end{aligned}
\end{equation}

The full Gaia XP spectral covariance matrices are unavailable. We therefore propagate the reported per-wavelength flux uncertainties assuming that errors at different wavelength samples are independent. Under this diagonal-covariance approximation, the variance in the predicted count rate due to XP flux uncertainty is:
\begin{equation}
\begin{aligned}
\sigma_{\mathrm{XP},i}^{2}(\boldsymbol{\theta})
&=\frac{1}{T^2}
\frac{
\displaystyle\sum_{k=1}^{K}
\left(w_k\lambda_kP_k\right)^2\sigma_{ik}^{2}
}{
\displaystyle
\left(\sum_{k=1}^{K}w_k\lambda_kP_k\right)^2
} 
&=
\left(\frac{A}{hc}\right)^2
\sum_{k=1}^{K}
\left(w_k\lambda_kP_k\right)^2\sigma_{ik}^{2}
\end{aligned}
\end{equation}

Thus, the total variance used in the likelihood is:
\begin{equation}
\begin{aligned}
s_i^2(\boldsymbol{\theta})
=
\sigma_{C,i}^{2}
+
\sigma_{\mathrm{XP},i}^{2}(\boldsymbol{\theta})
\end{aligned}
\end{equation}

Assuming Gaussian measurement errors and independence between
stars, the likelihood for the observational data is:
\begin{equation}
\begin{aligned}
\mathcal{L}(\mathcal{D}_{\rm obs}\mid\boldsymbol{\theta})
=
\prod_{i=1}^{N}
\frac{1}{\sqrt{2\pi s_i^2(\boldsymbol{\theta})}}
\exp\left[
-\frac{
\left(C_i-\mu_i(\boldsymbol{\theta})\right)^2
}{
2s_i^2(\boldsymbol{\theta})
}
\right]
\end{aligned}
\end{equation}
Equivalently, the log-likelihood is
\begin{equation}
\begin{aligned}
\ln\mathcal{L}(\mathcal{D}_{\rm obs}\mid\boldsymbol{\theta})
=
-\frac{1}{2}\sum_{i=1}^{N}
\left[
\ln\left(2\pi s_i^2(\boldsymbol{\theta})\right)
+
\frac{
\left(C_i-\mu_i(\boldsymbol{\theta})\right)^2
}{
s_i^2(\boldsymbol{\theta})
}
\right]
\end{aligned}
\end{equation}
All throughput values $P_k$ enter the predicted count rates through the wavelength integral and are therefore inferred jointly.

Laboratory measurements provide an informative but uncertain prior for the throughput vector. Denoting the laboratory measurements by $\mathcal{D}_{\rm lab}$, we write this prior as $\pi_{\rm lab}(\boldsymbol{\theta}\mid\mathcal{D}_{\rm lab})$. The laboratory values are not treated as exact; the throughput parameters are updated using the calibration-star observations. The prior may include correlations between wavelengths and need not factorize across $k$. If the laboratory uncertainties are assumed independent between wavelength samples, it may instead be written as
\begin{equation}
\begin{aligned}
\pi_{\rm lab}(\boldsymbol{\theta}\mid\mathcal{D}_{\rm lab}) =
\prod_{k=1}^{K}
\pi_{{\rm lab},k}(P_k\mid\mathcal{D}_{\rm lab})
\end{aligned}
\end{equation}

The posterior for the throughput vector, conditional on both the observational data and the laboratory-informed prior, is 
\begin{equation}
\begin{aligned}
p(\boldsymbol{\theta}\mid
\mathcal{D}_{\rm obs},\mathcal{D}_{\rm lab})
\propto
\mathcal{L}(\mathcal{D}_{\rm obs}\mid\boldsymbol{\theta})\,
\pi_{\rm lab}(\boldsymbol{\theta}\mid\mathcal{D}_{\rm lab})
\end{aligned}
\end{equation}
with physical bounds or other prior constraints on
$\boldsymbol{\theta}$ included as appropriate.

We used the Markov chain Monte Carlo (MCMC) ensemble sampler
\texttt{emcee} \citep{2013PASP..125..306F} to sample the posterior
distribution of the throughput parameters
$\boldsymbol{P}=(P_{\lambda_1},\ldots,P_{\lambda_K})$ at the
wavelengths of interest. To construct a pointwise estimate of the
throughput curve, we adopted an independence approximation across
wavelengths and treated each throughput parameter separately. At
each wavelength $\lambda_k$, we estimated the marginal posterior
density of $P_{\lambda_k}$ from its MCMC samples using kernel density
estimation (KDE). We ranked the retained MCMC samples
according to their KDE-estimated marginal density and selected the
50 samples with the highest density values. The point estimate was
defined as the median of these selected samples:
\begin{equation}
\tilde{P}_{\lambda_k}
=
\operatorname{median}
\left\{
P_{\lambda_k}^{(s)}:
s\in\mathcal{S}_{k,50}
\right\}
\end{equation}
where $\mathcal{S}_{k,50}$ denotes the indices of the 50 samples with
the highest KDE-estimated marginal density at $\lambda_k$.The resulting pointwise estimates
$\tilde{\boldsymbol{P}}=(\tilde{P}_{\lambda_1},\ldots,
\tilde{P}_{\lambda_K})$ define the throughput curve used in the
subsequent analysis. This estimator is a median of high-density
marginal samples. The wavelength-wise independence approximation
neglects posterior correlations between throughput parameters at
different wavelengths.

\section{Experiments and Results}
We selected the open cluster NGC 2477 to carry out CSST-MCI simulation observations and flux calibration validation. This cluster is an ideal target for meeting MCI’s high-precision photometric calibration requirements in dense stellar fields: it hosts 3,543 confirmed member stars, with an angular radius of 0.13 degrees and a stellar number density in excess of 10,000 stars per square degree\citep{2023A&A...673A.114H}. It fully covers the 7.5' $\times$ 7.5' field of view of the CSST-MCI, thus providing an abundant number of stellar sources for both flux calibration and large-scale flat-field correction. Furthermore, over 700 high-quality Gaia XP spectra have been acquired for this cluster field, which furnishes abundant empirical spectral constraints for subsequent spectral template construction, system throughput inversion, and Bayesian inference-based flux calibration.

\begin{figure*}
   \centering
   \includegraphics[scale=0.25]{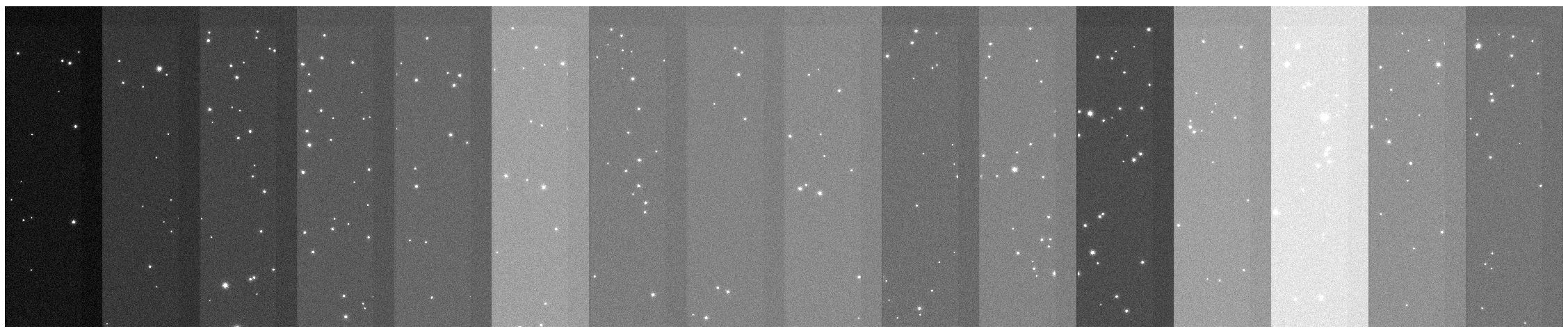}
   \caption{Simulated MCI r-band image with a 5-second exposure. This frame comprises readout signals from 16 channels together with the visual overscan region.}
   \label{image}
\end{figure*}

\begin{figure*}
   \centering
   \includegraphics[scale=0.4]{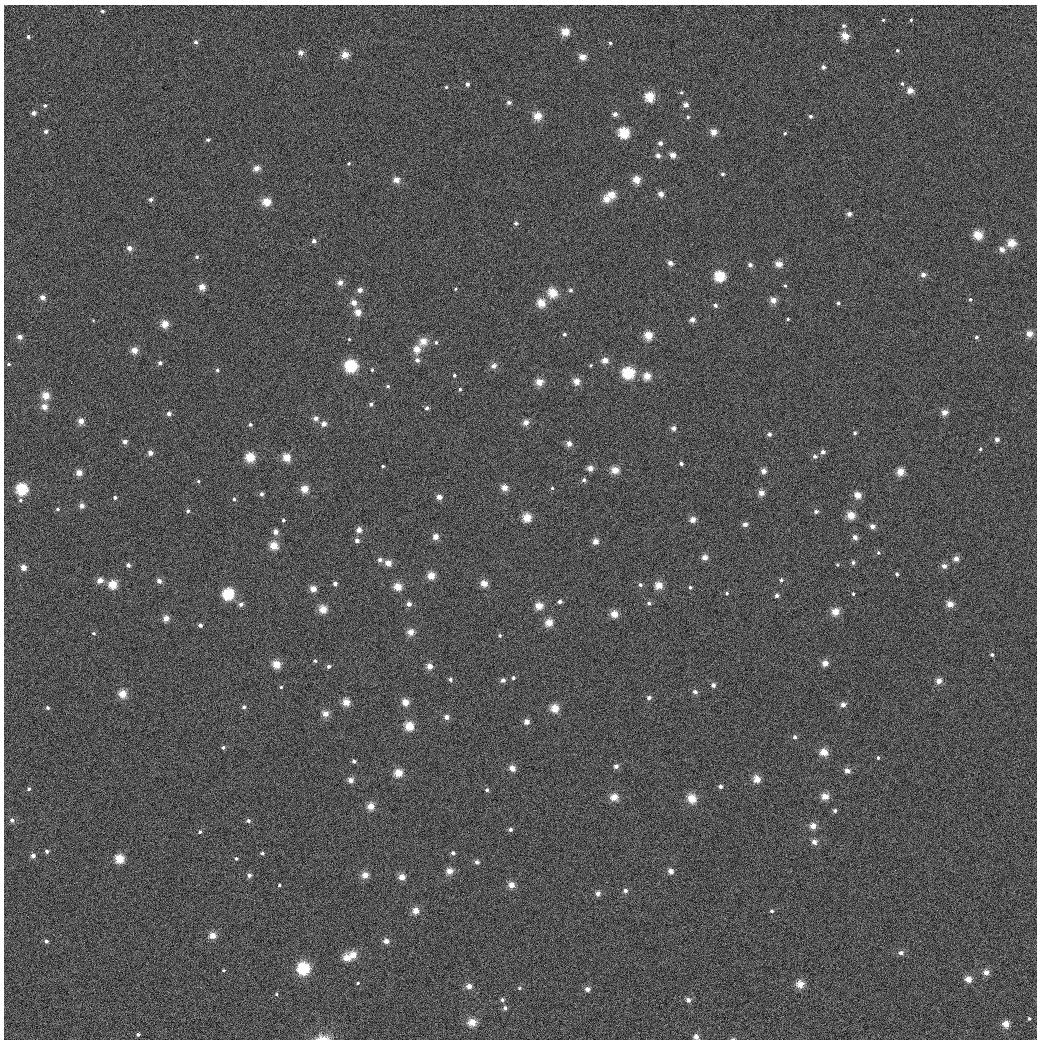}
   \caption{Reduced MCI r-band image using the MCI-pipeline. }
   \label{image}
\end{figure*}

\begin{figure*}
   \centering
   \includegraphics[scale=0.4]{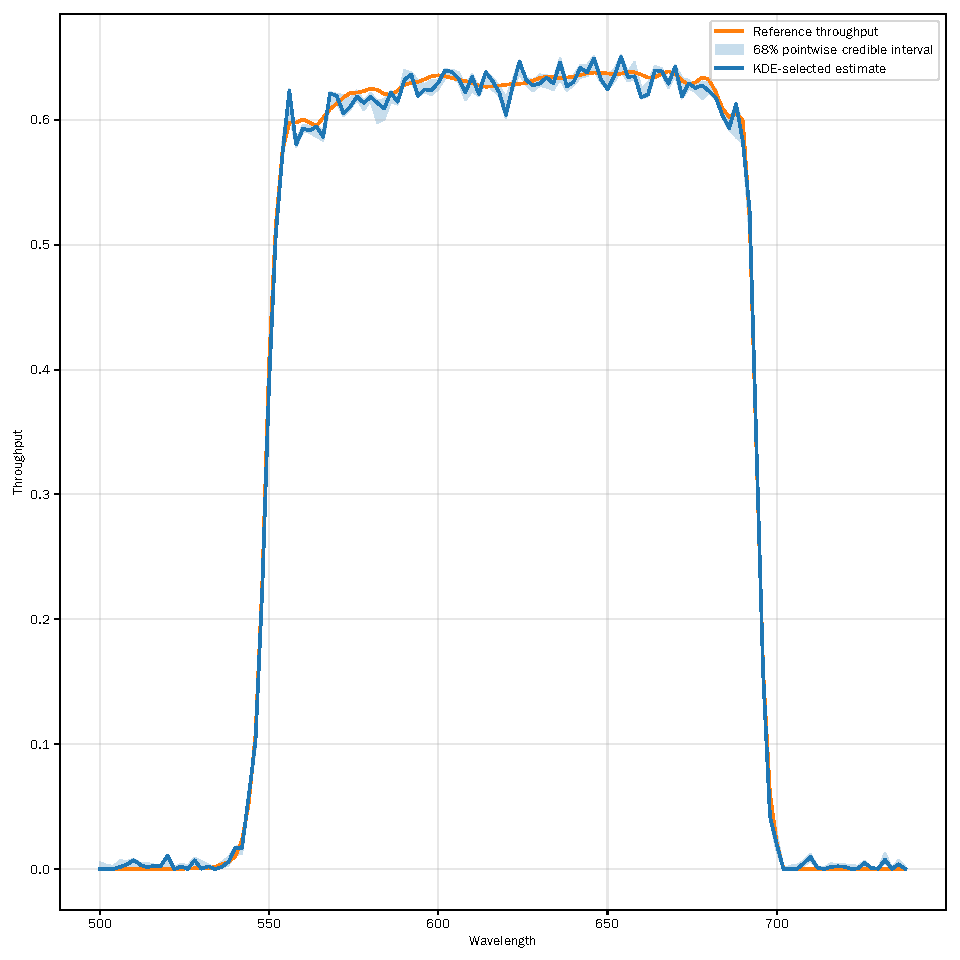}
   \caption{Throughput curve inferred using Bayesian inference. The blue line shows the point estimates derived from the median of the 50 MCMC samples with the highest KDE marginal density, and the solid orange line indicates the input model adopted in the simulation. The shaded band corresponds to the 68\% pointwise credible interval (16th $-$ 84th percentiles of all retained posterior samples). }
   \label{throughput}
\end{figure*}

In the MCI simulation process \citep{2026RAA....26b4006Y}, we adopted the empirical Gaia XP spectra of the cluster as the primary input. Combined with the point spread function (PSF) of the MCI optical system, the transmission characteristics of the r-band filter, and the astrometric effect model, we first conducted individual imaging simulations and single-source image generation for each star in the cluster. The initial field image was then constructed via superposition and fusion based on the actual Gaia coordinates of the stars. To maximize the fidelity of simulated images to the actual in-orbit observational characteristics of the MCI, our simulation accounts for not only the overall system throughput but also a comprehensive set of instrumental effects and background noise. We incorporate basic calibration-related instrumental background components, including bias, dark current, flat field and readout noise, together with accurate models for intrinsic detector effects such as charge transfer inefficiency (CTI), photo-response non-uniformity (PRNU), CCD blooming and radiation damage. Sky background and instrumental astrometric effects are further superimposed onto the simulated images. For the astrometric modelling, we adopt a microarcsecond-level relativistic astrometric model that fully implements corrections for stellar proper motion, annual parallax, gravitational light deflection, and stellar aberration. This ensured that the simulation accuracy of celestial spatial positions was consistent with the actual observational performance of MCI. Through multi-stage refined modeling and layer-by-layer superposition, we ultimately generated a 0th-order simulation image in the r-band that contains 300 stars. Figure~\ref{image} displays the simulated image within the MCI field of view.

Using the CSST-MCI dedicated data processing pipeline, we performed standardized full-process processing on the above 0th-order r-band simulation images. First, we systematically corrected instrumental effects including bias subtraction, flat-field correction, dark current subtraction, CTI effect correction, and cosmic ray identification and removal to eliminate photometric biases introduced by various instrumental factors. Subsequently, combining the geometric distortion model of the MCI optical system and prior astrometric correction results, we achieved precise astrometric calibration of the stellar targets in the field. Finally, adopting a source extraction algorithm optimized for dense fields, we performed efficient identification and flux measurement of stellar targets via aperture photometry, generating a standardized photometric source table for this dense field. This table contains the instrumental magnitudes, precise celestial coordinates, and position errors of 298 valid stars, establishing a high-quality data foundation for subsequent high-precision flux calibration.

To perform flux calibration using Bayesian inference, we carried out targeted preprocessing and model construction on the standardized photometric source table presented above. Photometric measurements of saturated stars suffer from significant nonlinear biases and thus cannot satisfy the requirements of high-precision flux calibration. We therefore performed rigorous saturation screening on these 298 valid stars based on their photometric signal strengths, pixel saturation criteria, and the pixel intensity distribution of the simulated images. In total, 84 saturated stars were rejected, and 214 unsaturated, high signal-to-noise ratio (SNR) stars were retained as the core sample for flux calibration. Using the high-precision empirical Gaia XP spectra of this core sample as input and the nominal response curve of the MCI r-band filter as the prior, we inverted the full optical system throughput curve $P_{\lambda}$  via Bayesian inference. The zero points of the STMAG and ABMAG systems can then be determined using Equations~\ref{eq:7} and \ref{eq:10}, respectively, from which the absolute magnitudes of the celestial sources are subsequently derived.

\begin{table*}
\setlength{\tabcolsep}{2mm} 
\centering
  \caption{Comparison of Flux Calibration Results for the MCI r-band simulation}
  \label{tab1}
  \begin{tabular}{rcccc}
    \toprule
     Parameters & Input model &  Inverted result & Offset  & Uncentainty \\
    \midrule
     STMAGZpt(r) & 23.782 mag& 23.777 mag & 0.005 mag & 0.001 mag\\
     ABMAGZpt(r) & 28.510 mag& 28.505 mag & 0.005 mag & 0.001 mag\\
    \bottomrule
  \end{tabular}
\end{table*}

\begin{table*}
\setlength{\tabcolsep}{2mm} 
\centering
  \caption{Residual Statistics for MCI r-band Flux Calibration}
  \label{tab2}
  \begin{tabular}{cccccc}
    \toprule
       & MEAN &  MEDIAN & STD & RMS & MAD \\
    \midrule
     Magnitude residual & 0.002 mag & 0.001 mag & 0.007 mag & 0.008 mag & 0.004 mag \\ 
    \bottomrule
  \end{tabular}
\end{table*}

\begin{figure*}
   \centering
   \includegraphics[scale=0.15]{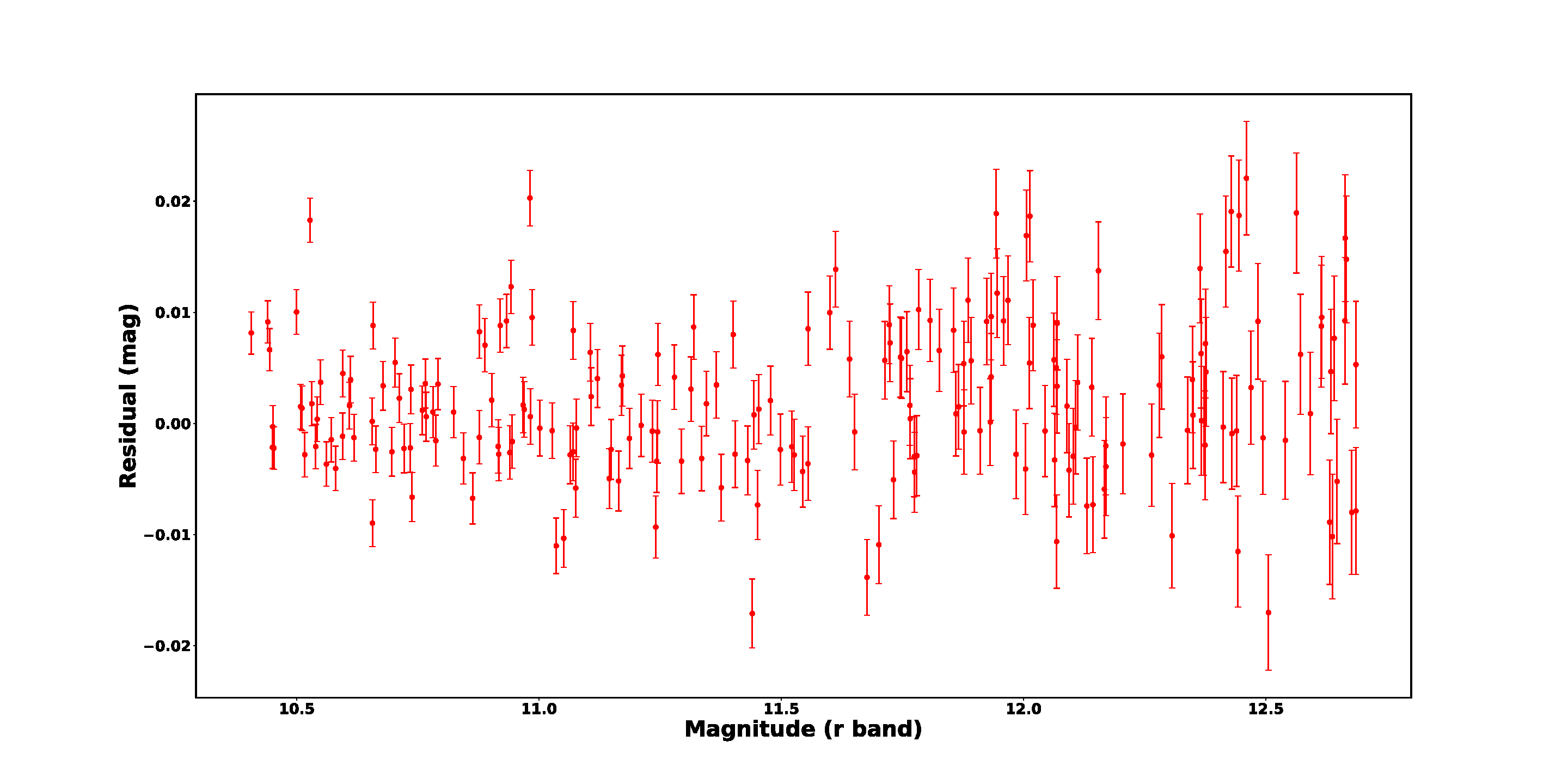}
   \caption{Magnitude residual of each star as a function of the calibrated magnitude.}
   \label{photdiff}
\end{figure*}

At each wavelength, the marginal posterior distribution of the throughput is summarized using its median and the 68\% equal-tailed pointwise credible interval, derived from the 16th and 84th percentiles of the retained MCMC samples. The throughput parameters at different wavelengths were fitted independently, and inter-wavelength covariance was not modeled. For the point estimate, we adopt the median of the 50 samples with the highest marginal density estimated via KDE, while the credible interval is computed using all retained posterior samples.  Figure~\ref{throughput} presents these point estimates alongside the wavelength-dependent 68\% credible intervals. The zero points are derived by forward propagation of throughput realizations, where the throughput at each wavelength is randomly sampled to construct a full throughput spectrum for each realization. This procedure is repeated 1000 times, yielding the mean values and associated uncertainties of the zero points, with a standard deviation of 0.001 mag. Table~\ref{tab1} lists the derived zero points and their uncertainties for the different magnitude systems. As can be seen, the inverted throughput closely reproduces the true throughput of the simulated system, and the zero points are recovered with excellent consistency, enabling reliable high-precision flux calibration.

Using the throughput inferred from the simulation data, we performed flux calibration for stars in the synthetic images and assessed the calibration accuracy by comparison with the simulation inputs. We derived the magnitude residual for each star and summarized their statistical properties in Table~\ref{tab2}, including the mean (MEAN), median (MEDIAN), standard deviation (STD), root-mean-square (RMS), and median absolute deviation (MAD).Figure~\ref{photdiff} shows the magnitude residual of each star as a function of the calibrated magnitude.

\section{Conclusion and Future Work}
We present a novel photometric flux calibration algorithm based on Bayesian inference, developed to meet the stringent high-precision photometric requirements of the CSST-MCI. The MCI hosts 30 broad-, medium-, and narrow-band filters with a wide passband coverage and large bandwidth span. 

Traditional calibration schemes, which rely on a standard photometric system with color-term correction, introduce non-negligible chromatic systematic errors when handling filters with bandwidths significantly different from the standard system, making them unable to satisfy the high-precision photometric demands of the MCI observation. To address this limitation, we adopt low-resolution XP spectra from the Gaia mission as prior inputs, combined with simulated observations of the dense open cluster NGC 2477. Within the Bayesian framework, we directly invert the MCI system throughput curve and flux conversion coefficients via the MCMC method, which fundamentally eliminates the systematic error propagation intrinsic to traditional color-term correction. Our simulations fully incorporate the MCI PSF, instrumental systematic effects, and celestial background noise, and are coupled with a photometric pipeline optimized for dense stellar fields to verify the robustness of the algorithm in complex observational scenarios.

The key results of this work are summarized as follows:
\begin{enumerate}
    \item The proposed algorithm achieves accurate, unbiased reconstruction of the core physical parameters of the MCI photometric system. Using the r band as a benchmark, the deviation between the inverted throughput and simulated ground truth remains at a low level, with the magnitude zero-point calibration error stably controlled within 0.005 mag.
    \item Statistical analysis of the post-calibration magnitude residuals yields a full-sample median residual of 0.001 mag and a MAD as low as 0.004 mag. This confirms that our algorithm effectively suppresses and eliminates the chromatic systematic errors that plague traditional methods, with calibration accuracy fully meeting the core scientific requirements for high-precision photometry with MCI.
    \item This algorithm fully relies on the observational characteristics of a large number of stars in dense star fields and exhibits significant advantages and unique value in the process of flux calibration: on the one hand, it provides sufficient prior constraints and observational data for Bayesian inference, reduces the inversion errors of the system response curve and flux conversion coefficient, and improves the stability and reliability of calibration; on the other hand, through different types of stars sharing the same observation and instrument environment, effective error suppression can be achieved via inter-sample mutual calibration. Combined with the multi-filter characteristics of MCI, it reduces the cross-error of filter calibration and ensures good consistency of full-band calibration accuracy.
\end{enumerate}

For future work, we plan to extend and validate the proposed algorithm from three key aspects. First, we will test its performance using real on-orbit observational data of CSST-MCI after its launch, and optimize the prior constraints to adapt to actual instrumental temporal variations. Second, the algorithm will be further extended to support joint multi-band calibration covering all 30 filters of MCI, aiming to further suppress cross-band systematic errors. Third, we will apply the calibration results derived from dense star fields to perform large-scale flat-field correction, thereby improving the overall photometric measurement accuracy and calibration precision of MCI.

\section*{Acknowledgements}
This work is supported by the science research grants from the China Manned Space Project with NO. CMS-CSST-2025-A19, CMS-CSST-2025-A06, CMS-CSST-2025-A10, and CMS-CSST-2025-A17. J. Z. would like to acknowledge the Shanghai Oriental Talents Program (QNKJ2025055).

\bibliographystyle{raa}
\bibliography{bibtex}

\end{CJK*}

\end{document}